\documentclass[aps,prd,reprint,preprintnumbers,superscriptaddress,showpacs,twocolumn]{revtex4-1}
\usepackage{latexsym,graphicx,amssymb,amsmath,mathrsfs}
\usepackage{setspace,bm}
\usepackage[breaklinks, colorlinks=true, pdfstartview=FitV, linkcolor=red, citecolor=blue, urlcolor=blue]{hyperref}
\usepackage[usenames]{color}
\usepackage{latexsym}
\usepackage{epstopdf}
\usepackage{mathtools}
\usepackage{url}
\usepackage{comment}
\usepackage{braket}
\usepackage{CJKutf8}
\usepackage{physics}
\usepackage{slashed}
\usepackage{bbold}
\usepackage{tikz}
\usetikzlibrary{arrows.meta}

\begin{document}

\title{Quantum magic and stabilizer geometry of the BEC--BCS crossover\\ in two-color QCD matter}
\author{Kouji Kashiwa}
\email[]{kashiwa@fit.ac.jp}
\affiliation{Department of Computer Science and Engineering, Faculty of Information Engineering, Fukuoka Institute of Technology, Fukuoka 811-0295, Japan}

\author{Riki Oshima}
\affiliation{Department of Physics, Saga University,
             Saga 840-8502, Japan}
             
\author{Hiroaki Kouno}
\affiliation{Department of Physics, Saga University,
             Saga 840-8502, Japan}

\begin{abstract}
We investigate quantum magic in dense two-color QCD matter using a QCD effective model in the mean-field approximation.
Each momentum-resolved quasiparticle sector is described as an effective single-qubit mixed state in a fixed Nambu--Gor'kov frame.
For these momentum-resolved BdG states, we derive an exact criterion for nonstabilizerness and a compact closed expression for the squared Bures distance to the stabilizer polytope.
At zero temperature, nonstabilizerness is maximal when the dispersion and pairing components have equal magnitudes, $|\Delta|=|\xi_\pm|$, showing that it is governed by their balance rather than by the pairing gap alone.
On the BCS side, the effective Fermi momentum is an exact stabilizer point even for a finite pairing gap, whereas no such finite-momentum point exists on the BEC side.
The conventional mean-field BEC--BCS crossover criterion thereby acquires a geometric interpretation as the emergence of this distinguished stabilizer point in the physical momentum domain.
\end{abstract}
\maketitle

\section{Introduction}
\label{sec:introduction}
The phase structure of quantum chromodynamics (QCD) at finite temperature ($T$) and quark chemical potential ($\mu$) is an important subject in nuclear and particle physics.
Lattice simulations of three-color QCD at finite density are difficult because of the well-known sign problem; see, e.g., Refs.\,\cite{deForcrand:2010ys,Nagata:2021bru,Nagata:2021ugx}.
Two-color QCD provides a useful theoretical framework for studying dense QCD matter and exhibits characteristic phenomena such as chiral symmetry breaking, diquark condensation, and the crossover from a Bose--Einstein condensate (BEC) to a Bardeen--Cooper--Schrieffer state (BCS): see, e.g., Refs.\,\cite{Hands:2007by,Sun:2007fc}.

In two-color QCD, the ground state can form a scalar diquark condensate at sufficiently high $\mu$.
In three-color QCD, on the contrary, dense matter is also expected to realize different pairing patterns, such as the color-flavor-locked (CFL) phase~\cite{Alford:1998mk,Schafer:1998ef,Evans:1999at,Alford:2001dt,Alford:2007xm}.
Although the diquark structure in two-color QCD somewhat differs from that of three-color QCD, the diquark condensate plays an analogous role and provides a valuable framework for exploring the QCD phase diagram.

Quantum-information concepts provide additional perspectives on many-body and thermal states.
In addition to entanglement~\cite{amico2008entanglement}, which is widely used to characterize quantum matter, nonstabilizerness~\cite{Bravyi:2004isx,Veitch:2012ttw,Howard:2014zwm}, usually referred to as quantum magic, provides a distinct characterization of quantum states; see Ref.\,\cite{Lyu:2026ohw} for recent developments.
Nonstabilizerness has recently been investigated in many-body fermionic systems, where it provides information beyond entanglement and can exhibit characteristic behavior across many-body phase boundaries~\cite{Collura:2024ida,Turkeshi:2026ivj}.
More recently, quantum magic has also attracted attention in high-energy physics, where nonstabilizerness has been investigated in scattering processes and proposed as a complementary quantum-information probe of particle dynamics and possible new physics~\cite{White:2026jjv,Robin:2026lqp}.
In contrast to these studies, here we investigate an effective model of two-color QCD using the momentum-resolved single-qubit states associated with individual Bogoliubov--de Gennes (BdG) blocks.
This setting allows us to characterize their stabilizer geometry analytically in the physically fixed Nambu--Gor'kov frame; for details of Nambu--Gor'kov formalism, see Ref.\,\cite{Huang:2004ik}.

Stabilizer states are a special class of quantum states that play a central role in quantum information due to their simple algebraic structure~\cite{Emerson:2013zse,11346080}.
They can be characterized as simultaneous eigenstates of a commuting set of Pauli operators.
The mixed states obtained by probabilistically combining the stabilizer states form the stabilizer polytope~\cite{Bravyi:2004isx,Reichardt:2004uit,Heinrich:2019aei}, whose geometry is illustrated later in Fig.~\ref{fig:stabilizer_concept}.
Any quantum state, pure or mixed, lying outside this polytope possesses quantum magic, or nonstabilizerness.
The term ``magic''  originates from the role of nonstabilizer states as resources that, when combined with Clifford operations, enable universal quantum computation.
Unlike entanglement measures that rely on a specified subsystem partition, the single-qubit quantum magic considered here can be characterized directly for each effective qubit state.
This makes it particularly convenient for the momentum-resolved BdG description employed in this study.
The geometry of the stabilizer polytope has also attracted recent attention in connection with the structure and typicality of quantum magic~\cite{Junior:2025cmf,Liu:2026nsp}.

As the temperature increases, the thermal state generally becomes more mixed and can eventually enter the stabilizer polytope.
Once the state enters the polytope, its quantum magic vanishes exactly at finite temperature.
This motivates us to examine how thermal mixing affects the stabilizer geometry, while its connection to the BEC--BCS crossover becomes particularly transparent in the zero-temperature limit.
In our previous study~\cite{Kashiwa:2026hiy}, we investigated the local information geometry of the BdG thermal states in dense two-color QCD matter using the Bures metric~\cite{bures1969extension} and quantum Fisher information~\cite{helstrom1969quantum,Braunstein:1994zz}.
Here, we instead study their Bures distance to the single-qubit stabilizer polytope.
Within a QCD effective model, the mean-field approximation allows each momentum-resolved quasiparticle sector to be represented as a single-qubit mixed state.
This simple structure enables a fully analytic treatment of the stabilizer geometry of the momentum-resolved quasiparticle states.

The main results of this work are fully analytic.
First, we derive an exact stabilizer condition for each momentum-resolved BdG block.
Second, we obtain a closed-form expression for its Bures distance to the single-qubit stabilizer polytope.
Third, we show that the conventional mean-field BEC--BCS crossover criterion acquires a simple geometric interpretation: a distinguished stabilizer point first enters the physical momentum domain at zero momentum when $\mu = M$ and moves to finite momentum for $\mu > M$.
Thus, our result provides a geometric interpretation of the established crossover criterion, rather than an alternative criterion for the crossover itself.

The paper is organized as follows. 
Section~\ref{sec:model} shows the effective BdG thermal state.
Section~\ref{sec:frame} introduces the stabilizer geometry of the momentum-resolved quasiparticle states.  
The closed Bures-distance formula is derived in Sec.~\ref{sec:bures}.
Insights into the BEC--BCS crossover are presented in Sec.~\ref{sec:becbcs}.
Section~\ref{sec:summary} is devoted to the summary.

\section{Effective BdG thermal state}
\label{sec:model}
In this study, we consider a two-flavor and two-color Nambu--Jona-Lasinio (NJL) model with scalar-type quark-antiquark and scalar-type diquark interactions.
A standard form of the Lagrangian is given by
\begin{align}
    \mathcal{L}
    &= \bar{q} (i\gamma^\nu\partial_\nu - m_0 + \mu\gamma^0) q
     + G_\mathrm{S} \left[ (\bar{q} q)^2 + (\bar{q} i\gamma_5\bm\tau q)^2 \right]
    \nonumber\\
    &+ G_\mathrm{D} \left( \bar{q} i\gamma_5\tau_2 t_2 C\bar q^T \right)
           \left( q^T C i\gamma_5\tau_2 t_2 q\right),
    \label{eq:lagrangian}
\end{align}
where $q$ denotes the quark field, $C$ is the charge-conjugation matrix, $m_0$ is the current quark mass, $G_\mathrm{S}$ and $G_\mathrm{D}$ are coupling constants, and $\tau_2$ and $t_2$ act in flavor and color spaces, respectively; see Ref.\,\cite{Huang:2004ik} for details of two-flavor color superconductivity and its effective-model description.

In the mean-field approximation, the constituent quark mass $M$ and the real diquark gap $\Delta$ appear in the thermodynamic potential and are defined as
\begin{align}
    M &= m_0 - 2G_\mathrm{S} \langle \bar{q} q \rangle,
    ~~~
    \Delta = -2G_\mathrm{D} \langle q^T C i\gamma_5\tau_2t_2q \rangle.
\end{align}
The normal single-particle energy becomes
\begin{align}
    E_p &= \sqrt{p^2 + M^2},
\end{align}
where $p = \|\bm{p} \|$ is the magnitude of the three-dimensional momentum $\bm{p}$.
We then define
\begin{align}
    \xi_\pm(p) &= E_p\pm\mu,~~~~
    E_\Delta^\pm(p) = \sqrt{\xi_\pm^2(p)+\Delta^2}.
\label{eq:dispersions}
\end{align}

By introducing the Nambu--Gor'kov spinor $\Psi$ as
\begin{align}
    \Psi(p)=
    \begin{pmatrix}
        q(p)\\ q^C(-p)
    \end{pmatrix},
    \qquad
    q^C=C\bar q^T,
\end{align}
the Lagrangian density in the mean-field approximation becomes
\begin{align}
    {\mathcal L}_\mathrm{MF}
    = \frac{1}{2} \bar{\Psi}(p) S^{-1}_{\mathrm{NG}}(p) \Psi(p)
    - \frac{(M-m_0)^2}{4G_\mathrm{S}} - \frac{|\Delta|^2}{4G_\mathrm{D}},
\end{align}
where the mean-field inverse Nambu--Gorkov propagator $S^{-1}_\mathrm{NG}$ has a block structure such as
\begin{align}
    S^{-1}_\mathrm{NG}(p)=
    \begin{pmatrix}
        \slashed p + \mu \gamma^0 - M & i \gamma_5 \tau_2 t_2 \Delta \\
        i \gamma_5 \tau_2 t_2 \Delta^* & \slashed p - \mu\gamma^0 - M
    \end{pmatrix},
    \label{eq:SNG_inverse}
\end{align}
here $\slashed p = \gamma_\mu p^\mu$ with the four-dimensional momentum $p^\mu$.
Using ${\cal L}_\mathrm{MF}$, we can evaluate the mean-field thermodynamic potential; for details, see, e.g., Refs.\,\cite{Brauner:2009gu,Kashiwa:2012xm}.
The explicit thermodynamic potential and gap equations are not needed for the analytic geometry developed in the following.
For analytical considerations, $M$ and $\Delta$ may be regarded as given mean-field parameters.
Their dependence on $T$ and $\mu$, as determined by the gap equations, does not alter the blockwise geometric results derived in the following.

In the eigenbasis of the Dirac Hamiltonian,
\begin{align}
    H_\mathrm{D} u_\pm(p)=\pm E_p u_\pm(p),
\end{align}
with $H_\mathrm{D}=\bm{\alpha}\cdot\bm{p}+\beta_\mathrm{D}M$,
$\alpha_i=\gamma^0\gamma_i$, and $\beta_\mathrm{D}=\gamma^0$,
the Nambu--Gor'kov Hamiltonian $H_\mathrm{NG}$ can be projected onto the positive- and negative-energy sectors separately.
After taking into account the color--flavor structure of the diquark pairing, each sector is described by the effective BdG Hamiltonian
\begin{align}
    h_\pm(p)
    &=
    \begin{pmatrix}
        \xi_\pm(p) & \Delta\\
        \Delta     & -\xi_\pm(p)
    \end{pmatrix}
    = \xi_\pm(p)\sigma_z+\Delta\sigma_x,
    \label{eq:Hamiltonian_BdG}
\end{align}
where $\xi_\pm(p)=E_p\pm\mu$.
This is the standard BdG form for a paired fermionic system; see Ref.~\cite{de2018superconductivity}.
Although Eq.~(\ref{eq:Hamiltonian_BdG}) has the same algebraic form as the conventional $2\times2$ BdG Hamiltonian, its ingredients have a characteristic relativistic QCD origin. In particular, the two branches $\xi_\pm$ reflect the relativistic particle--charge-conjugate structure, while $M$ and $\Delta$ encode chiral dynamics and color superconductivity, respectively.
Here and in the following, the term ``single qubit'' refers to the effective two-level pseudospin associated with each $2\times2$ BdG block, rather than to a microscopic physical qubit of the underlying QCD many-body system. The two components are the particle and charge-conjugate sectors of the Nambu--Gor'kov representation after projection onto a given Dirac-energy sector. Accordingly, the density matrix introduced below characterizes the normalized thermal state of this effective BdG pseudospin.

The normalized Gibbs state of the effective BdG pseudospin is given by
\begin{align}
    \rho_\pm(p)
    = \frac{e^{-h_\pm(p)/T}}{\operatorname{Tr} e^{-h_\pm(p)/T}}
    = \frac{1}{2} \Bigl[ I + \bm r_\pm(p) \cdot \bm{\sigma} \Bigr],
\label{eq:gibbs}
\end{align}
where $I$ is the identity matrix and the Bloch vector is
\begin{align}
    \bm{r}_\pm(p)
    &= - R_\pm(p) \left( \frac{\Delta}{E_\Delta^\pm(p)},
                         0,
                         \frac{\xi_\pm(p)}{E_\Delta^\pm(p)} \right)
    \nonumber\\
    &= (r_{\pm,x},0,r_{\pm,z}),
    \label{eq:bloch}
\end{align}
with
\begin{align}
    R_\pm (p)
    &= \tanh \left[\frac{E_\Delta^\pm (p)}{T}\right].
    \label{eq:purityradius}
\end{align}
For more details, see Ref.\,\cite{Kashiwa:2026hiy}.
The length of the Bloch vector is $\| \bm r_\pm \|=R_\pm$.
Thus, the $T$-dependence enters through the radial coordinate $R_\pm$ in the Bloch ball, whereas the relative magnitudes of $\Delta$ and $\xi_\pm$ determine the orientation of the Bloch vector in the $x$--$z$ plane.
It is useful to introduce a pseudospin angle $\theta_\pm$ by
\begin{align}
    \sin \theta_\pm = \frac{\Delta}{E_\Delta^\pm}, 
    ~~~
    \cos \theta_\pm = \frac{\xi_\pm}{E_\Delta^\pm}.
    \label{eq:angle}
\end{align}
The state is specified by the two quantities $R_\pm$ and $\theta_\pm$.

\section{Quantum magic of quasiparticle states}
\label{sec:frame}
The stabilizer structure considered in this work is defined with respect to the Pauli operators in the Nambu--Gor'kov representation of the effective BdG Hamiltonian.
We fix this common Pauli frame for all momenta, in which $\sigma_z$ and $\sigma_x$ represent the dispersion and pairing terms, respectively.
A momentum-dependent Bogoliubov transformation that diagonalizes each BdG block mixes these physically specified components and thereby changes the Pauli frame with respect to which the stabilizer set is defined.
Such a transformation is therefore not regarded as a change of basis within the fixed stabilizer structure considered here.

For a single qubit, the six pure stabilizer states are the eigenstates of the three Pauli matrices~\cite{Junior:2025cmf}.
The set of all statistical mixtures of these states forms the single-qubit stabilizer polytope, denoted by $\mathrm{STAB}_1$, where the subscript indicates the number of qubits.
Since a statistical mixture of two qubit states has a Bloch vector given by the corresponding weighted average of their Bloch vectors, mixtures of neighboring stabilizer states trace straight line segments between the stabilizer vertices.

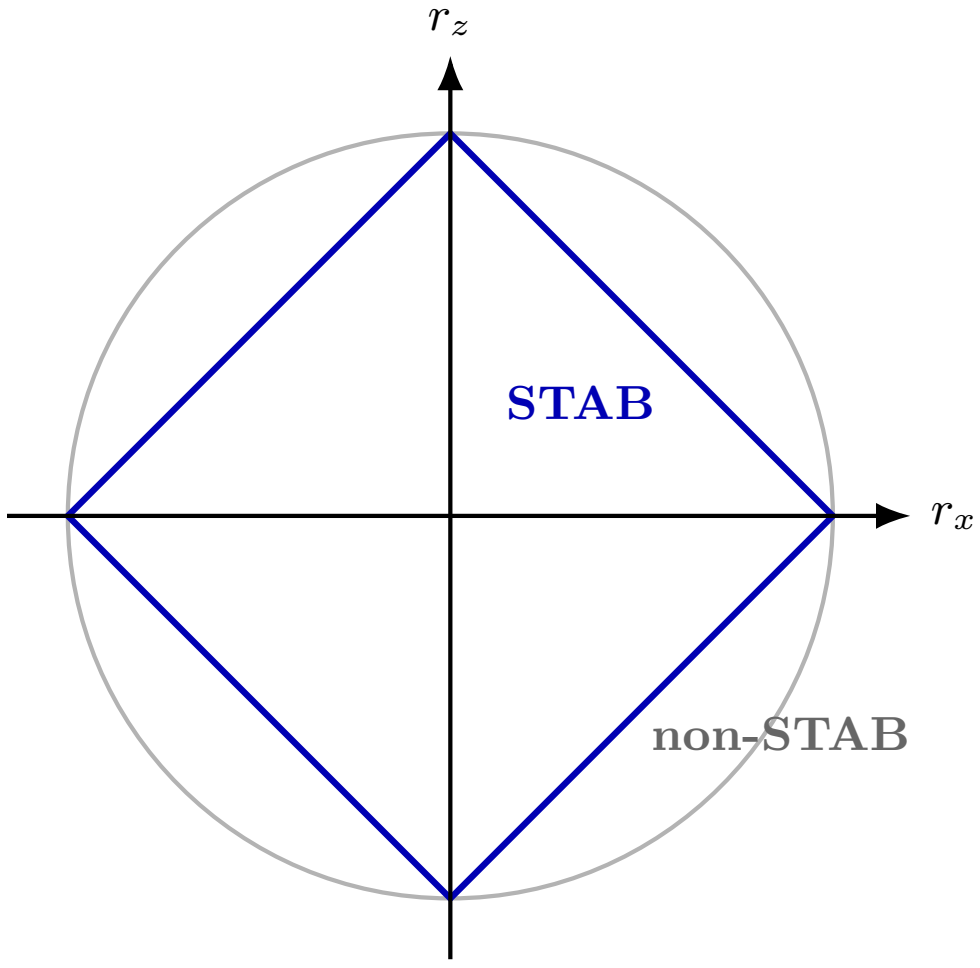
\begin{figure}[t]
\centering
\begin{tikzpicture}[scale=1.15,>=Latex,every node/.style={font=\small}]
\draw[gray!60, line width=0.8pt] (0,0) circle (2.2);
\draw[blue!70!black, line width=1.2pt]
    (2.2,0) --
    (0,2.2) --
    (-2.2,0) --
    (0,-2.2) --
    cycle;
\draw[->, line width=0.8pt] (-2.55,0) -- (2.65,0) node[right] {$r_x$};
\draw[->, line width=0.8pt] (0,-2.55) -- (0,2.65) node[above] {$r_z$};
\node[blue!70!black] at (0.75,0.65) {\textbf{STAB}};
\node[gray!80!black] at (1.9,-1.25) {\textbf{non-STAB}};
\end{tikzpicture}
\caption{
Schematic illustration of the single-qubit stabilizer geometry in the
$x$--$z$ plane.
The circle denotes the pure-state boundary of the Bloch ball, while the
diamond denotes the $x$--$z$ cross section of the stabilizer polytope.
States inside the diamond belong to the stabilizer (STAB) region,
whereas those outside belong to the nonstabilizer (non-STAB) region.}
\label{fig:stabilizer_concept}
\end{figure}

In the Bloch representation, $\mathrm{STAB}_1$ is given by
\begin{align}
    \mathrm{STAB}_1
    &=\Bigl\{ ~\rho~ \, \Bigl| \, \, |r_x|+|r_y|+|r_z| \leq 1 \, \Bigr\},
    \label{eq:stabpolytope}
\end{align}
which forms an octahedron with vertices $(\pm1,0,0)$, $(0,\pm1,0)$, and $(0,0,\pm1)$~\cite{Heinrich:2019aei}, where $\rho = \frac{1}{2}(I+\bm r\cdot\bm\sigma)$.
Since the BdG Bloch vector has $r_y=0$, only the $x$--$z$ cross section of the stabilizer polytope is relevant.
This cross section forms a diamond defined by
\begin{align}
    |r_x|+|r_z| \leq 1.
\end{align}
This diamond-shaped cross section is illustrated in Fig.~\ref{fig:stabilizer_concept}.
We refer to this two-dimensional cross section as the stabilizer diamond.
We therefore define the stabilizer coordinate
\begin{align}
    S_\pm(p;T,\mu) \equiv |r_{\pm,x}| + |r_{\pm,z}|.
    \label{eq:Sdef}
\end{align}
Using Eq.\,(\ref{eq:bloch}), this quantity becomes
\begin{align}
    S_\pm
    &= R_\pm(p) \frac{|\Delta|+|\xi_\pm|}{E_\Delta^\pm}. 
    \label{eq:Sbdg}
\end{align}
Therefore, the stabilizer criterion is given by
\begin{align}
    \begin{aligned}
    S_\pm \leq 1 &~~\Longleftrightarrow~~ \rho_\pm \in \mathrm{STAB}_1, \\
    S_\pm > 1 &~~\Longleftrightarrow~~ \rho_\pm \notin \mathrm{STAB}_1.
    \end{aligned}
    \label{eq:criterion}
\end{align}
Thus, $S_\pm>1$ is the necessary and sufficient condition for quantum magic (nonstabilizerness) of the momentum-resolved quasiparticle state.

In terms of $R_\pm$ and $\theta_\pm$, $S_\pm$ becomes
\begin{align}
    S_\pm &= R_\pm \left(|\sin \theta_\pm| + |\cos \theta_\pm| \right).
    \label{eq:Spolar}
\end{align}
Thus, for fixed $M$, $\Delta$, $p$, and branch, increasing temperature reduces $R_\pm$ without changing the pseudospin orientation, driving the state radially toward and eventually into the stabilizer diamond.
Since $|\sin\theta_\pm| + |\cos\theta_\pm| \leq \sqrt{2}$, magic is absent for any pseudospin orientation when
\begin{align}
    R_\pm \leq \frac{1}{\sqrt{2}}.
    \label{eq:radialthreshold}
\end{align}
Equivalently,
\begin{align}
    R_\pm \leq \frac{1}{\sqrt{2}}
    ~~\Longrightarrow~~ \rho_\pm \in \mathrm{STAB}_1.
    \label{eq:thermalbound}
\end{align}

For each fixed momentum and branch, we obtain the pseudospin orientation-independent sufficient condition at finite $T$ as
\begin{align}
    T \geq \frac{E_\Delta^\pm(p)}{\operatorname{arctanh}(1/\sqrt{2})}.
    \label{eq:Tbound}
\end{align}
The exact boundary between stabilizer and nonstabilizer states still depends on $\theta_\pm$ through Eq.\,(\ref{eq:Spolar}).
This condition is sufficient, but not necessary, for the absence of nonstabilizerness because it follows from the maximum possible value of $|\sin\theta_\pm|+|\cos\theta_\pm|$.
This bound applies to each momentum and branch separately and does not define a global temperature above which all momentum sectors become stabilizer.
In a cutoff model such as the NJL model, a uniform sufficient bound may be obtained by maximizing the quasiparticle energy over the finite momentum domain.
In an unbounded continuum theory, by contrast, no finite uniform bound follows from Eq.\,(\ref{eq:Tbound}) because the quasiparticle energy grows without bound at large momentum.
Nevertheless, the exact stabilizer condition remains Eq.\,(\ref{eq:criterion}), and the state approaches the stabilizer boundary at large momentum as the dispersion term becomes dominant.

The finite-temperature bound (\ref{eq:Tbound}) illustrates how thermal mixing suppresses nonstabilizerness.
In the following, however, we focus mainly on the zero-temperature limit, where the relation between stabilizer geometry and the balance of pairing and dispersion becomes particularly transparent.
At $T=0$, $R_\pm \to 1$ for a nonzero quasiparticle gap; the simultaneous limit $\Delta=\xi_\pm=0$ is excluded from this statement.
We then have
\begin{align}
    S_\pm(T=0)
    &=\frac{|\Delta|+|\xi_\pm|}
    {E_\Delta^\pm}. 
    \label{eq:Szero}
\end{align}
At $T=0$, the state is nonstabilizer when both $\Delta\neq0$ and $\xi_\pm\neq0$, since $S_\pm>1$.
For $\Delta=0$ or $\xi_\pm=0$, we have $S_\pm=1$, and the state lies at the vertex of the stabilizer diamond.
For fixed $\Delta^2+\xi_\pm^2$, $S_\pm$ is maximal when
\begin{align}
    |\Delta|=|\xi_\pm|,
    \label{eq:balance}
\end{align}
where $S_\pm=\sqrt{2}$.
Thus, the maximum reflects the balance between the pairing and dispersion components of the BdG pseudo-spin, rather than the magnitude of the pairing gap alone.

The condition (\ref{eq:balance}) has a simple geometric interpretation.
At $T=0$, we have
\begin{align}
    |r_{\pm,x}| = |r_{\pm,z}| = \frac{1}{\sqrt{2}},
\end{align}
so that the Bloch vector points along the angular bisector between two neighboring vertices of the stabilizer diamond, reflecting equal contributions from the pairing and dispersion terms.

\section{Exact Bures distance to stabilizer polytope}
\label{sec:bures}
Distance-based geometric measures provide a natural way to quantify nonstabilizerness relative to the stabilizer polytope.
Recent work has investigated the geometry of the stabilizer polytope using the trace distance~\cite{Junior:2025cmf}, while fidelity- and Bures-distance projections onto various convex sets of quantum states and operations have also been studied from a broader information-geometric perspective~\cite{Afham:2026ipv}.
In particular, fidelity-based optimal convex approximations of arbitrary qubit states by convex mixtures of Pauli eigenstates have been studied analytically~\cite{Zhou:2021ziw}.
Since the convex hull of the six Pauli eigenstates coincides with the single-qubit stabilizer polytope, this problem is closely related to the present construction.
Here, we specialize the Bures projection onto the stabilizer polytope to the momentum-resolved BdG states in two-color QCD matter, whose Bloch vectors are restricted to the Nambu--Gor'kov $x$--$z$ plane.
Owing to this restricted structure and the particular geometry of the single-qubit stabilizer polytope, the optimization can be carried out analytically.
As shown in the following, the result admits a compact closed form that depends only on the stabilizer coordinate $S$.

In this study, we employ the squared Bures distance~\cite{bures1969extension,Uhlmann:1986fko}
\begin{align}
    d_B^2(\rho,\sigma) = 2 \left[ 1 - \sqrt{F(\rho,\sigma)} \right],
    \label{eq:buresdef}
\end{align}
where $F(\rho,\sigma)$ denotes the Uhlmann fidelity,
\begin{align}
    F(\rho,\sigma)
    &= \left( \mathrm{Tr} \, \sqrt{\sqrt{\rho} \, \sigma \sqrt{\rho}} \right)^2. 
    \label{eq:fidelitydef}
\end{align}
For qubit states
\begin{align}
    \rho &= \frac{1}{2}(I+\bm{r}\cdot\bm{\sigma}),~~~~
    \sigma = \frac{1}{2}(I+\bm{s}\cdot\bm{\sigma}),
\end{align}
with Bloch vectors $\bm{r}$ and $\bm{s}$, the fidelity is given by
\begin{align}
    F(\rho,\sigma)
    & = \frac{1}{2} \left[ 1 + \bm{r} \cdot \bm{s}
      + \sqrt{ ( 1 - \|\bm{r}\|^2 )( 1 - \|\bm{s}\|^2) } \right].
\label{eq:qubitfidelity}
\end{align}
The Bures distance to the stabilizer polytope is then defined as
\begin{align}
    d_B^2(\rho,\mathrm{STAB}_1)
    &= \min_{\sigma \in \mathrm{STAB}_1} d_B^2(\rho,\sigma). 
    \label{eq:distancepolytope}
\end{align}
Thus, minimizing the Bures distance to the stabilizer polytope is equivalent to maximizing the fidelity over $\mathrm{STAB}_1$.

Since the BdG Bloch vector lies in the $x$--$z$ plane, we have
\begin{align}
    \bm{r}=(r_x,0,r_z).
\end{align}
The stabilizer polytope and the fidelity are invariant when the signs of the corresponding components of $\bm r$ and $\bm s$ change simultaneously.
We can therefore take $r_x, r_z \geq 0$ without loss of generality.
For a nonstabilizer state in this quadrant,
\begin{align}
    S = r_x + r_z > 1.
\end{align}
The fidelity maximization over the full stabilizer polytope can then be reduced first to
\begin{align}
    s_y=0,~~~~ s_x, s_z \geq 0,~~~~ s_x + s_z \leq 1,
    \label{eq:reduced_stab}
\end{align}
and then to the boundary edge
\begin{align}
    s_y = 0,~~~~ s_x, s_z \geq 0,~~~~ s_x + s_z = 1. 
    \label{eq:stab_edge}
\end{align}
The proof of these reductions is given in Appendix~\ref{app:global_max}.
We parameterize this edge as
\begin{align}
    \bm{s} = (u,0,1-u),~~~~~ 0 \leq u \leq 1.
    \label{eq:edge}
\end{align}
The fidelity is then
\begin{align}
    F(u)
    = \frac{1}{2} \Bigl[ 1 &+ r_z + (r_x-r_z)u
    \nonumber\\
                           &+ \sqrt{2(1 - r_x^2 - r_z^2) u(1-u)} \Bigr].
    \label{eq:Fu}
\end{align}
For convenience, we define
\begin{align}
    A = r_x - r_z, ~~~~ Q = 1 - r_x^2 - r_z^2,
\end{align}
and introduce $v=2u-1$.
The stationary condition $dF/du=0$ gives 
\begin{align}
    A = \sqrt{2Q} \frac{v}{\sqrt{1-v^2}}
    ~~\Longrightarrow~~\, 
    v=\frac{A}{\sqrt{A^2+2Q}}.
\end{align}
Since $F(u)$ is concave on $0\leq u\leq1$, the stationary point corresponds to the unique global maximum for $1<S<\sqrt{2}$.
Using 
\begin{align}
    A^2 + 2Q = (r_x - r_z)^2 + 2(1 - r_x^2 - r_z^2) = 2 - S^2,
\end{align}
we obtain
\begin{align}
    u_*= \frac{1}{2} \left[ 1 + \frac{r_x-r_z}{\sqrt{2-S^2}} \right],
    \label{eq:us}
\end{align}
where $1<S<\sqrt{2}$.
At the endpoint $S=\sqrt{2}$, where $r_x=r_z=1/\sqrt{2}$, Eq.\,(\ref{eq:us}) formally gives $0/0$. In this special case $A=Q=0$, and Eq.~(\ref{eq:Fu}) is independent of $u$; hence the maximizing stabilizer state is not unique and any $0 \leq u \leq 1$ is optimal. 
For $1<S<\sqrt{2}$, $u_*$ specifies the unique fidelity-maximizing stabilizer state on the boundary edge.
Since $r_x^2 + r_z^2 \leq 1$, we have
\begin{align}
    (r_x-r_z)^2 = 2(r_x^2+r_z^2)-(r_x+r_z)^2 \leq 2 - S^2,
\end{align}
which guarantees $0 \leq u_* \leq 1$.
Substituting $u_*$ into Eq.\,(\ref{eq:Fu}) yields
\begin{align}
    F_{\mathrm{STAB}_1}(\rho)
    &\equiv \max_{\sigma \in \mathrm{STAB}_1} F(\rho,\sigma)
    \nonumber\\
    &= \frac{1}{2} + \frac{1}{4} \left[ S + \sqrt{2-S^2} \right].
\label{eq:Fstab}
\end{align}
The condition $S=1$ corresponds to the stabilizer boundary.
Although the fidelity-maximizing stabilizer state depends separately on $r_x$ and $r_z$ through $u_*$, Eq.\,(\ref{eq:Fstab}) shows that the optimized fidelity depends only on $S$.
Consequently, all nonstabilizer states in the $x$--$z$ plane with the same $S$ have the same Bures distance from the stabilizer polytope.
For $S \leq 1$, the state $\rho$ itself belongs to $\mathrm{STAB}_1$, and thus we can choose $\sigma=\rho$ in the fidelity maximization, which gives $F_{\mathrm{STAB}_1}(\rho)=F(\rho,\rho)=1$.
Equation\,(\ref{eq:Fstab}) correctly approaches this value as $S \to 1$.

For convenience, combining Eqs.\,(\ref{eq:buresdef}) and (\ref{eq:Fstab}), we define the squared Bures distance as a function of the stabilizer coordinate $S$ by
\begin{align}
    \mathcal{D}(S) &=
    \begin{cases}
        0, & 0 \leq S \leq 1,\\[2mm]
        2 - 2 \sqrt{F_{\mathrm{STAB}_1}(\rho)}, & 1 < S \leq \sqrt{2}.
    \end{cases}
    \label{eq:exactdistance}
\end{align}
For the BdG state,
\begin{align}
    d_{B,\pm}^2(p;T,\mu)
    &= \mathcal{D}\left[S_\pm(p;T,\mu)\right],
    \label{eq:bdgdistance}
\end{align}
where $S_\pm$ is given by Eq.\,(\ref{eq:Sbdg}).
The function $\mathcal{D}(S)$ is zero at $S=1$ and increases monotonically in the nonstabilizer region.
Its maximum is obtained at $S=\sqrt{2}$ as
\begin{align}
    \mathcal{D}_{\max}
    &= 2 \left( 1 - \frac{1}{2} \sqrt{2 + \sqrt{2}} \right).
    \label{eq:Dmax}
\end{align}
For a zero-temperature BdG block, this maximum corresponds to $|\Delta|=|\xi_\pm|$.
Near the stabilizer boundary, let $S=1+\epsilon$ with $0<\epsilon\ll1$.
The expansion of Eq.\,\eqref{eq:exactdistance} gives
\begin{align}
    \mathcal{D}(1 + \epsilon) &= \frac{\epsilon^2}{4} + \mathcal{O}(\epsilon^3).
    \label{eq:boundaryexpansion}
\end{align}
The absence of a linear term shows that the squared Bures distance turns on quadratically as the Bloch vector crosses the boundary of the stabilizer diamond.
The Bures distance itself is linear to the leading order in the displacement from the boundary.

\section{BEC--BCS crossover and stabilizer point}
\label{sec:becbcs}
The conventional distinction between the BEC and BCS regimes, at the mean-field quasiparticle level, is provided by the condition~\cite{Sun:2007fc}
\begin{align}
    \mu = M.
    \label{eq:becbcscondition}
\end{align}
Although this condition is often referred to as the BEC--BCS crossover point, it corresponds to the appearance of a real effective Fermi momentum ($p_\mathrm{F}$) in the quasiparticle spectrum and may be accompanied by a weak nonanalyticity in thermodynamic quantities at $T=0$.

When $\mu > M$, a real effective Fermi momentum exists as
\begin{align}
    p_\mathrm{F} = \sqrt{\mu^2 - M^2}.
    \label{eq:pF}
\end{align}
At the effective Fermi momentum, the stabilizer property becomes
particularly transparent. Since
\begin{align}
\xi_-(p_\mathrm{F})=0,
\end{align}
the BdG Hamiltonian reduces to
\begin{align}
    h_-(p_\mathrm{F})=\Delta \, \sigma_x.
\end{align}
The corresponding thermal state is therefore
\begin{align}
    \rho_-(p_\mathrm{F})
    &= \frac{1}{2} \left[ I - \tanh \left(\frac{|\Delta|}{T}\right)
                              \operatorname{sgn}(\Delta)\sigma_x \right],
\end{align}
where $\operatorname{sgn}(\cdot)$ denotes the sign function.
This state lies on the $x$ axis of the Bloch ball and therefore satisfies the stabilizer condition for any $T$.
At $T=0$, $\rho_-(p_\mathrm{F})$ becomes a pure stabilizer state even for a finite pairing gap.
More generally, for any temperature,
\begin{align}
    S_-(p_\mathrm{F}) = \tanh \left( \frac{|\Delta|}{T} \right) \leq 1,
    \label{eq:SpF}
\end{align}
and therefore
\begin{align}
    d_{B,-}^2(p_\mathrm{F};T,\mu)=0,~~~~\mu > M.
    \label{eq:stabilizerpoint}
\end{align}
Thus, the quasiparticle state at the effective Fermi momentum is a stabilizer state and has no quantum magic.

When $\mu<M$, the equation $\xi_-(p)=0$ has no real solution.
Therefore, the particular finite-momentum stabilizer point in Eq.\,\eqref{eq:stabilizerpoint} is absent.
At $T=0$ and for $\Delta\neq0$, every finite $p$ satisfies
$\xi_-(p)\neq0$.
Since both $|\Delta|$ and $|\xi_-(p)|$ are nonzero, Eq.\,(\ref{eq:Szero}) gives
\begin{align}
    S_- (p) > 1.
\end{align}
Thus, the quasiparticle state has quantum magic for all finite $p$, including $p=0$, in the Nambu--Gor'kov frame.
If the momentum domain is extended to arbitrarily large $p$, however, $S_-(p)\to1$ as $p\to\infty$ because the dispersion term becomes dominant.
In the NJL model, the physical momentum domain is restricted by the ultraviolet cutoff.

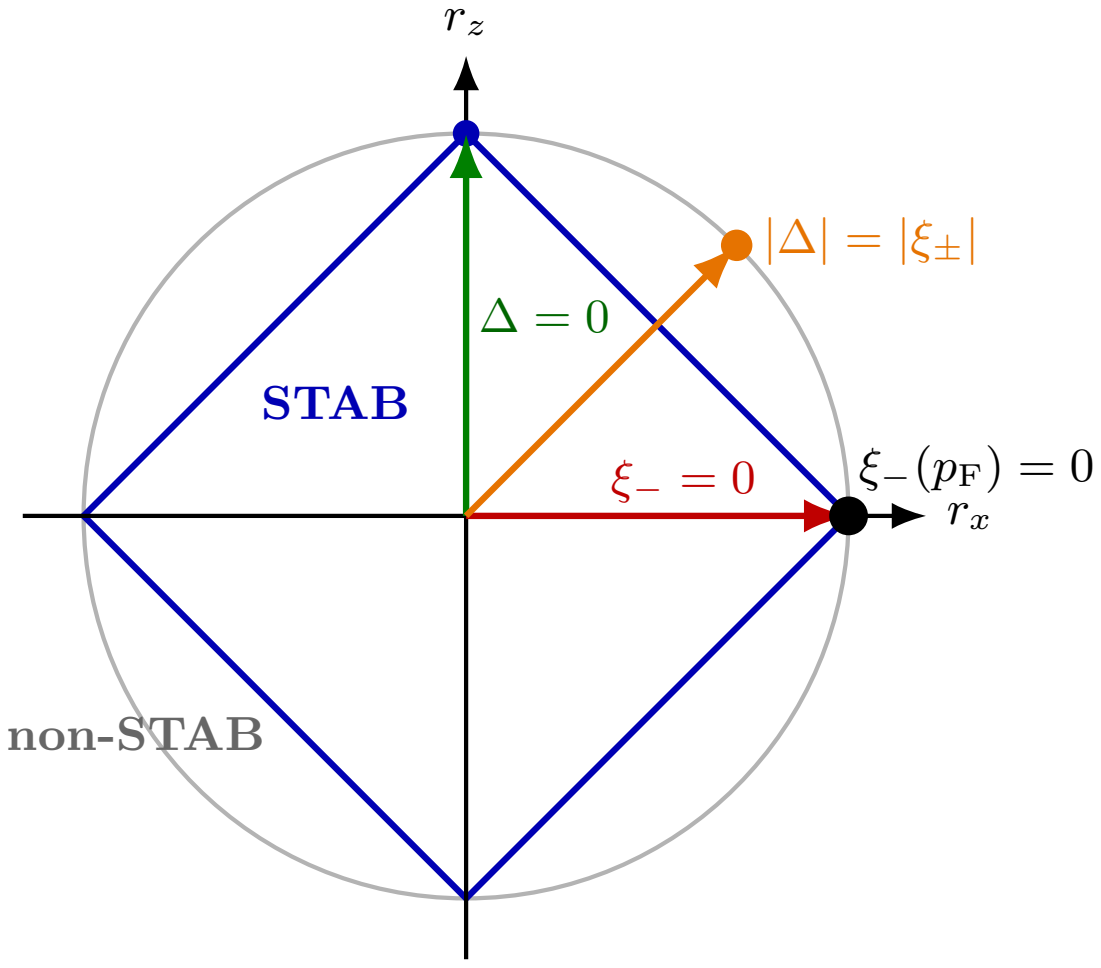
\begin{figure}[t]
\centering
\begin{tikzpicture}[scale=1.15,>=Latex,every node/.style={font=\small}]
\draw[gray!60, line width=0.8pt] (0,0) circle (2.2);
\draw[blue!70!black, line width=1.2pt] (2.2,0) -- (0,2.2) -- (-2.2,0) -- (0,-2.2) -- cycle;
\draw[->, line width=0.8pt] (-2.55,0) -- (2.65,0) node[right] {$r_x$};
\draw[->, line width=0.8pt] (0,-2.55) -- (0,2.65) node[above] {$r_z$};
\filldraw[blue!70!black] (2.2,0) circle (2pt);
\filldraw[blue!70!black] (0,2.2) circle (2pt);
\draw[->, red!75!black, very thick] (0,0) -- (2.2,0);
\node[red!75!black, align=center] at (1.25,0.20) {$\xi_-=0$};
\draw[->, green!50!black, very thick] (0,0) -- (0,2.2);
\node[green!40!black, align=left] at (0.45,1.15) {$\Delta=0$};
\coordinate (M) at (1.556,1.556);
\draw[->, orange!90!black, very thick] (0,0) -- (M);
\filldraw[orange!90!black] (M) circle (2.4pt);
\node[orange!90!black, align=center, anchor=west] at (1.6,1.58) {$|\Delta|=|\xi_\pm|$};
\filldraw[black] (2.2,0) circle (3pt);
\node[align=center, anchor=west] at (2.15,0.27) {$\xi_-(p_\mathrm{F})=0$};
\node[blue!70!black] at (-0.75,0.65) {\textbf{STAB}};
\node[gray!80!black] at (-1.9,-1.25) {\textbf{non-STAB}};
\end{tikzpicture}
\caption{Stabilizer geometry of the BdG state at $T=0$. The Bures nonstabilizerness is maximal for $|\xi_\pm|=|\Delta|$, while the effective Fermi momentum on the BCS side corresponds to the stabilizer vertex $\xi_-(p_\mathrm{F})=0$.}
\label{fig:stabilizer_geometry}
\end{figure}

At the BEC--BCS crossover condition $\mu=M$, the solution of $\xi_-(p)=0$ first appears at $p=0$.
Thus, the conventional mean-field crossover condition has a simple geometric interpretation:
\begin{align}
    \begin{aligned}
    \mu < M &: ~~ && \text{no real solution of } \xi_-(p)=0,\\
    \mu = M &: ~~ && \xi_-(0)=0,\\
    \mu > M &: ~~ && \xi_-(p_\mathrm{F})=0.
    \end{aligned}
\end{align}
Figure~\ref{fig:stabilizer_geometry} shows the geometric location of the stabilizer point associated with $\xi_-=0$.
The three cases above show that this point first enters the physical momentum domain at $p=0$ when $\mu=M$ and moves to the finite momentum $p_\mathrm{F}=\sqrt{\mu^2-M^2}$ for $\mu>M$.
This construction does not define a new criterion for the BEC--BCS crossover, but provides a stabilizer-geometric interpretation of the established mean-field condition $\mu=M$.

The present construction is complementary to the information geometry studied previously~\cite{Kashiwa:2026hiy}.
The Bures metric and the associated quantum Fisher information characterize the local distinguishability between infinitesimally neighboring thermal states in parameter space.
By contrast, the quantity considered here measures the distance of a given state from the entire stabilizer polytope.
The two constructions therefore probe different geometric properties of the same momentum-resolved BdG state.

The present analysis is based on momentum-resolved quasiparticle states obtained from the two-color NJL model within the mean-field approximation.
Thus, the present analysis establishes the quantum magic of the effective quasiparticle states, while the relation to the quantum magic of the full many-body state of two-color QCD remains to be investigated.
Nevertheless, this simplified description allows us to clarify analytically how the relative magnitudes of the dispersion and pairing terms determine the quantum magic of the quasiparticle state.

Entanglement-related quantities have also been used to characterize the BEC--BCS crossover~\cite{Sun:2007sys,diniz2026bcs}.
For a BCS-type two-mode state, the particle--hole mode entanglement becomes maximal at $\xi_-(p_\mathrm{F})=0$, whereas the quantum magic considered here vanishes exactly at the same point.
Thus, entanglement and quantum magic characterize different aspects of the quasiparticle state at the effective Fermi momentum.

\section{Summary}
\label{sec:summary}
We have investigated the stabilizer geometry of momentum-resolved BdG quasiparticle states in two-color QCD within the mean-field NJL model at finite temperature ($T$) and quark chemical potential ($\mu$).
Each momentum and quasiparticle branch is represented by a single-qubit thermal state in a fixed Nambu--Gor'kov frame, which allows the stabilizer geometry to be treated analytically.
We derived an exact stabilizer criterion and a closed expression for the squared Bures distance to the single-qubit stabilizer polytope.
For nonstabilizer states in the $x$--$z$ plane, the optimized fidelity depends only on the stabilizer coordinate $S=|r_x|+|r_z|$, despite the fact that the closest stabilizer state depends separately on the two Bloch-vector components.

At zero temperature, the distance is maximal when the pairing and dispersion components have equal magnitudes, $|\Delta|=|\xi_\pm|$.
Thus, the nonstabilizerness reflects the balance between the pairing and dispersion components rather than the magnitude of the pairing gap alone.
For the minus branch, the BEC--BCS crossover has a simple stabilizer-geometric interpretation in terms of $\mu$ and the constituent quark mass $M$:
(1) For $\mu<M$, no real three-dimensional momentum $\bm{p}$ satisfies $\xi_-(p)=0$, and the quasiparticle state remains nonstabilizer at every finite momentum for $T=0$ and $\Delta \neq 0$.
(2) At $\mu = M$, the stabilizer point first appears at $p=0$.
(3) For $\mu > M$, it moves to the finite effective Fermi momentum $p_\mathrm{F} = \sqrt{\mu^2 - M^2}$, where the state lies on the $\sigma_x$ stabilizer axis even for a finite pairing gap.
Thus, the established mean-field BEC--BCS criterion acquires a stabilizer-geometric interpretation: the emergence of an effective Fermi momentum corresponds to the appearance of a stabilizer point in momentum space.

The present results characterize effective momentum-resolved BdG quasiparticle states rather than the quantum magic of the full QCD many-body state.
In particular, the stabilizer-geometric interpretation should not be regarded as a direct statement about the confined hadronic degrees of freedom in the low-density BEC regime.
Establishing a connection to many-body nonstabilizerness is an interesting direction for future work.
The blockwise construction may also be extended to color-superconducting phases of three-color QCD, including the CFL phase, although its multigap structure and additional constraints require a more involved analysis.

\begin{acknowledgments}
This work is supported by the Japan Society for the Promotion of Science (JSPS) KAKENHI Grant Number JP22H05112.
\end{acknowledgments}

\appendix
\section{Global fidelity maximization over stabilizer polytope} 
\label{app:global_max}
Here we justify that the fidelity maximization in Sec.~\ref{sec:bures} can be restricted to the edge in Eq.\,(\ref{eq:edge}).

Let us consider an arbitrary stabilizer state with Bloch vector
\begin{align}
    \bm{s}=(s_x,s_y,s_z),
\end{align}
and define
\begin{align}
    \bm{s}'=(|s_x|,0,|s_z|).
\end{align}
First, $\bm{s}'$ is also a valid stabilizer Bloch vector, since
\begin{align}
    |s_x'|+|s_z'| \le |s_x|+|s_y|+|s_z| \le 1.
\end{align}
Moreover, since $r_x,r_z\geq0$, we have
\begin{align}
    \bm{r}\cdot\bm{s}'
    &= r_x |s_x| + r_z |s_z|
    \geq r_x s_x + r_z s_z
    = \bm{r}\cdot\bm{s},
\end{align}
while
\begin{align}
    \|\bm{s}'\|^2
    &= s_x^2 + s_z^2
    \leq s_x^2 + s_y^2 + s_z^2
    = \|\bm{s}\|^2.
\end{align}
The first inequality increases the inner-product contribution to the fidelity, whereas the second implies
\begin{align}
    \sqrt{1 - \|\bm{s}'\|^2} \ge \sqrt{1 - \|\bm{s}\|^2} 
\end{align}
and therefore also increases the square-root contribution in Eq.\,(\ref{eq:qubitfidelity}).
Hence, we have
\begin{align}
    F(\bm{r},\bm{s}') \geq F(\bm{r},\bm{s}).
\end{align}
Thus, for every stabilizer state $\bm{s}$, there exists a stabilizer state $\bm{s'}$ in the first quadrant of the $x$-$z$ plane whose fidelity with $\bm{r}$ is at least as large. Therefore, the fidelity maximization can be restricted, without loss of generality, to
\begin{align}
    s_y=0,~~~s_x,s_z\geq0,~~~s_x+s_z\leq1.
    \label{eq:app_domain}
\end{align}

We next check whether the maximum can occur in the interior of the region in Eq.\,(\ref{eq:app_domain}).
For a pure input state, $\|\bm{r}\|=1$, the square-root term in Eq.\,(\ref{eq:qubitfidelity}) vanishes, so that the fidelity is linear in $\bm{s}$.
Its maximum over the convex region in Eq.\,(\ref{eq:app_domain}) is therefore attained on the boundary.
For a mixed state, an interior maximum must satisfy
\begin{align}
    \frac{\partial F}{\partial s_i}
    &= \frac{1}{2} \left[ r_i - \sqrt{1-\|\bm{r}\|^2} \frac{s_i}{\sqrt{1-\|\bm{s}\|^2}} \right] =0,
    \label{eq:nabla_F}
\end{align}
where $i=x,z$.
These stationarity conditions can be written in vector form as
\begin{align}
    \bm{r} &= \sqrt{1-\|\bm{r}\|^2} \frac{\bm{s}}{\sqrt{1-\|\bm{s}\|^2}}.
    \label{eq:app_stationary}
\end{align}
Thus, $\bm{r}$ and $\bm{s}$ must be parallel.
Comparing the magnitudes of the two sides of Eq.\,(\ref{eq:app_stationary}) gives 
\begin{align}
    \|\bm{r}\| = \sqrt{1-\|\bm{r}\|^2} \frac{\|\bm{s}\|}{\sqrt{1-\|\bm{s}\|^2}},
\end{align}
which implies
\begin{align}
    \|\bm{s}\|=\|\bm{r}\|.
\end{align}
Together with the parallelism of $\bm{r}$ and $\bm{s}$, this shows that the stationarity conditions have the unique solution
\begin{align}
    \bm{s}=\bm{r}.
    \label{eq:sr}
\end{align}
Since we are interested in the nonstabilizer region, $S=r_x+r_z>1$.
This solution (\ref{eq:sr}), however, does not belong to the feasible region, since
\begin{align}
    s_x + s_z = r_x + r_z = S > 1.
\end{align}
Hence, no interior stationary point exists in the region defined by Eq.\,(\ref{eq:app_domain}).
Since the fidelity is continuous and the region is compact, the maximum must therefore be attained on its boundary.
In the $s_x$--$s_z$ plane, the conditions in Eq.\,(\ref{eq:app_domain}) define a triangle with vertices $(0,0)$, $(1,0)$, and $(0,1)$.
The three edges of this triangle are
\begin{align}
    s_x = 0, ~~~ s_z = 0, ~~~ s_x + s_z = 1.
\end{align}
It therefore remains to maximize the fidelity on each of these three edges.

A global maximum cannot occur in the interior of either axis edge, $s_x=0$ or $s_z=0$.
Indeed, from Eq.\,(\ref{eq:nabla_F}), we have
\begin{align}
    \left. \frac{\partial F}{\partial s_x} \right|_{s_x=0} = \frac{r_x}{2}>0,
    ~~~~
    \left. \frac{\partial F}{\partial s_z} \right|_{s_z=0} = \frac{r_z}{2}>0.
\end{align}
For a nonstabilizer qubit state satisfying $S = r_x + r_z > 1$ and $\|\bm{r}\| \leq 1$, both $r_x$ and $r_z$ are strictly positive.
Thus, at an interior point of the edge $s_x=0$, increasing $s_x$ while keeping $s_z$ fixed increases the fidelity.
Similarly, at an interior point of the edge $s_z=0$, increasing $s_z$ while keeping $s_x$ fixed increases the fidelity.
Hence, neither axis edge can contain a global maximum in its interior.
The endpoints $(1,0)$ and $(0,1)$ lie on the remaining edge $s_x + s_z=1$, while $(0,0)$ cannot be a maximum by the same derivative argument.
Therefore, a global maximizer can always be chosen on
\begin{align}
    s_y = 0,~~~s_x, s_z \geq 0,~~~ s_x + s_z = 1.
\end{align}
This is precisely the edge parameterized in Eq.\,(\ref{eq:edge}).
Consequently, the optimization leading to Eqs.\,(\ref{eq:Fu})--(\ref{eq:Fstab}) is global over the full single-qubit stabilizer polytope.

\bibliography{ref.bib}

\end{document}